\documentclass[aps,prb,reprint,superscriptaddress,floatfix,amsmath,amssymb]{revtex4-2}
\usepackage{amsmath,amssymb,latexsym,mathrsfs,amsfonts}
\usepackage{graphicx}
\usepackage{subfigure}

\usepackage{dcolumn}
\usepackage{epstopdf}
\usepackage{bm}
\usepackage{microtype}
\usepackage{needspace}
\usepackage{multirow}
\usepackage{color}
\usepackage{soul}
\usepackage{mathtools}

\begin{document}

\title{Symmetry-adapted molecular orbitals in quasi-one-dimensional \textit{A}$_2$Cr$_3$As$_3$ superconductors} \preprint{1}

\author{Chenchao Xu}
\thanks{These authors contributed equally to this work.}
\affiliation{School of Physics, Hangzhou Normal University, Hangzhou 310036, P. R. China}

\author{Siqi Wu}
\thanks{These authors contributed equally to this work.}
\affiliation{Foundation Science Education Center, Hangzhou City University, Hangzhou 310015, China}

\author{Hai-Qing Lin}
 \email[E-mail address: ]{hqlin@zju.edu.cn}
 \affiliation{School of Physics, Zhejiang University, Hangzhou 310058, China}
 \affiliation{Institute for Advanced Study in Physics, Zhejiang University, Hangzhou 310058, China}

\author{Chao Cao}
 \email[E-mail address: ]{ccao@zju.edu.cn}
 \affiliation{Center for Correlated Matter, Zhejiang University, Hangzhou 310058, China}
 \affiliation{School of Physics, Zhejiang University, Hangzhou 310058, China}
 \affiliation{Institute for Advanced Study in Physics, Zhejiang University, Hangzhou 310058, China}

 \date{\today}
 \begin{abstract}
 We develop 6-orbital models based on symmetry adapted molecular orbitals
 for K$_2$Cr$_3$As$_3$ and Cs$_2$Cr$_3$As$_3$ to identify 
 the electronic origin of their different magnetic and pairing tendencies. 
 The leading magnetic modes in both compounds have the same upper-triangle 
 orbital character but different momentum dependences. In K$_2$Cr$_3$As$_3$, 
 the ferromagnetic spin-fluctuations and triplet pairing are supported by the three-dimensional Fermi surface pockets around the zone-corner. 
 In Cs$_2$Cr$_3$As$_3$, the corresponding pockets become missing around the zone-corner, and the upper-triangle orbitals mainly contributes to
 the quasi-one-dimensional sheets, leading to weaker ferromagnetic response 
 but enhanced finite-momentum fluctuations. Triplet pairing remains favorable over 
 a broad parameter region, yet $d$-wave pairing becomes leading 
 near the magnetic instability. These results identify the Fermi-surface distribution 
 of molecular-orbital character as key to the magnetic response and pairing 
 competition in chromium arsenides.
 \end{abstract}
 
 \maketitle

\raggedbottom
 
\section{Introduction}
Experiments on the chromium arsenide 
superconductors~\cite{Bao2015,Tang2015Rb,Wang2015,Mu2018,Tang2015Cs} 
provide evidence for unconventional pairing,
although the gap symmetry has yet to be established. 
Penetration-depth and specific-heat measurements indicate line nodes
in K$_2$Cr$_3$As$_3$~\cite{Pang2015Nodes,Shao2018SpecificHeat},
compatible with several candidate pairing states. 
Muon-spin rotation ($\mu$SR) measurements of K$_2$Cr$_3$As$_3$
and Cs$_2$Cr$_3$As$_3$ likewise favor line-nodal fits~\cite{Adroja2015KMuSR,Adroja2017CsMuSR}.
The suppression of $T_c$ by nonmagnetic impurity scattering further
supports a non-$s$-wave state~\cite{Liu2016Impurity}.
Early upper-critical-field measurements were interpreted using a singlet
model with electron spins constrained along the Cr chains~\cite{Balakirev2015Hc2}.
Subsequent angular-dependent measurements instead favored predominantly
triplet pairing~\cite{Zuo2017Hc2}.
Nuclear magnetic resonance (NMR) measurements of the anisotropic
superconducting Knight shift subsequently provided evidence for
spin-triplet pairing in K$_2$Cr$_3$As$_3$~\cite{Yang2021Triplet}.
A spin-triplet description also provides a framework for interpreting
the recently reported field-dependent superconducting
phases~\cite{Ogawa2026MultiplePhases}.

The magnetic fluctuations observed in these compounds offer a possible
microscopic origin for unconventional pairing.
NMR and nuclear quadrupole resonance (NQR) reveal low-energy spin fluctuations,
including ferromagnetic (FM) correlations, in the Na, K, and Rb
compounds~\cite{Zhi2015NMR,Yang2015RbNMR,Luo2019FMQCP}.
In K$_2$Cr$_3$As$_3$, FM correlations coexist with finite-momentum
antiferromagnetic (AFM) excitations observed by inelastic neutron
scattering~\cite{Taddei2017Neutron,Taddei2023Gapless}.
The magnetic response also changes across the series, with weaker
FM spin fluctuations in Cs$_2$Cr$_3$As$_3$ than in
K$_2$Cr$_3$As$_3$~\cite{Zhi2016CsNMR}.
These observations raise the question of which electronic states support 
the different magnetic responses and how their material dependence influences 
superconducting pairing.

To address this question, we develop a symmetry-adapted molecular-orbital (MO) framework
for K$_2$Cr$_3$As$_3$ and Cs$_2$Cr$_3$As$_3$, with three MOs associated with
each inequivalent Cr triangle.  Our MO construction extends the single-tube MO model of
Zhong et al.~\cite{Zhong2015MOBands} and complements the three-MO description~\cite{Wu2015Triplet}.
In our construction, each MO can be explicitly expressed as linear combinations of Cr 3$d$ orbitals with relative phases fixed by 
crystal symmetry. The resulting 6-MO tight-binding models reproduce the low-energy bands 
throughout the Brillouin zone and resolve contributions from MOs of the same symmetry 
on different triangles even within a single Fermi-surface (FS) sheet. 
With intratriangle Coulomb interactions expressed in this basis, 
we use the random-phase approximation (RPA) to identify the FS states 
most relevant to pairing, and examine whether the same MOs dominate 
both these states and the leading magnetic modes.

\section{Computational Details}
\subsection{Density Functional Theory Calculation Parameters}
Our calculations were performed within density functional theory (DFT) using the 
Quantum Espresso package\cite{Giannozzi2017QE}. 
The generalized gradient approximation of Perdew Burke Ernzerhof (PBE)\cite{Perdew1996PBE} and
the optimized norm-conserving Vanderbilt pseudopotentials\cite{Hamann2013ONCV,Schlipf2015SG15} 
were adopted. We used a plane-wave kinetic energy cutoff of 95~Ry and 
A $\Gamma$-centered $6\times6\times12$ $\mathbf k$-point mesh, with Gaussian 
smearing of 0.01 Ry. The calculations of K$_2$Cr$_3$As$_3$  and Cs$_2$Cr$_3$As$_3$ 
were performed with experimental crystal structure\cite{Bao2015,Tang2015Cs}.

\begin{figure*}[tp]
\centering
\includegraphics[width=\textwidth]{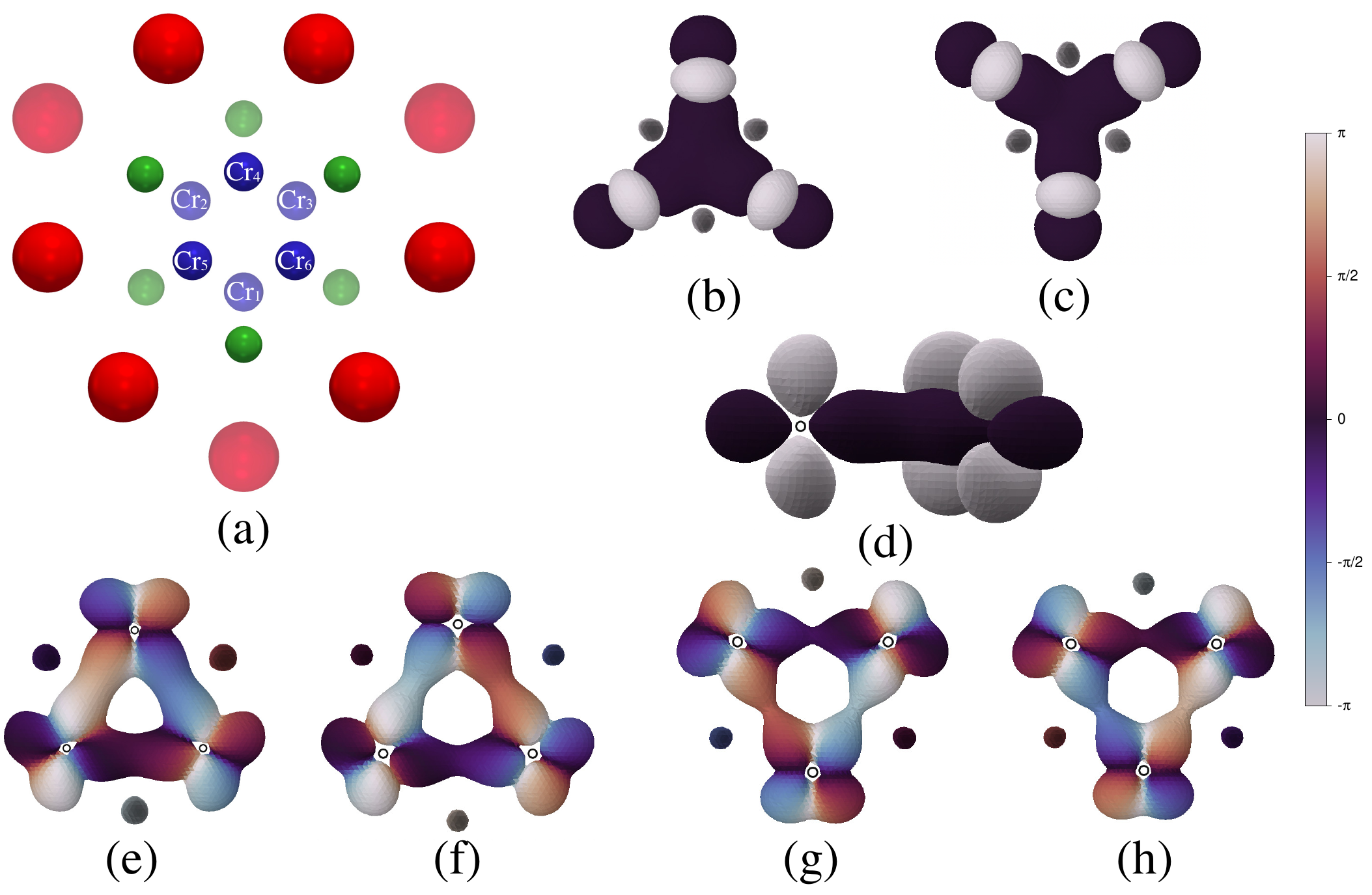}
\caption{Crystal structure and symmetry-adapted molecular orbitals
of \textit{A}$_2$Cr$_3$As$_3$ (\textit{A}=Na, K, Rb, and Cs).
(a) Top view along $c$ of the Cr--As tube and surrounding alkali-metal atoms.
Blue, green, and red spheres denote Cr, As, and alkali-metal atoms, respectively.
The lower Cr$_1$--Cr$_3$ triangle at $z=0$ (surrounded by fewer alkali-metal atoms)
and the upper Cr$_4$--Cr$_6$ triangle at $z=0.5$ (surrounded by more alkali-metal
atoms) are labeled $\mathrm{I}$ and $\mathrm{II}$, respectively.
(b),(c) Top views of $\mathrm{MO}_{z^2}^{\mathrm{II}}$ and
$\mathrm{MO}_{z^2}^{\mathrm{I}}$, respectively; (d) side view of the
$\mathrm{MO}_{z^2}^{\ell}$ orbital shape.
(e),(f) The $\mathrm{MO}_{xy,\pm}^{\mathrm{II}}$ orbital doublet on
the upper triangle II.
(g),(h) The $\mathrm{MO}_{xy,\pm}^{\mathrm{I}}$ orbital doublet on
the lower triangle I.
The MO isosurfaces are colored by the complex phase. 
The DFT band structures of these compounds were reported previously~\cite{Xu2020}. }
\label{fig:mo_construction}
\end{figure*}

\subsection{Construction of 6-MO Model}
\textit{A}$_2$Cr$_3$As$_3$ (\textit{A}=Na, K, Rb, and Cs) crystallize in the
noncentrosymmetric hexagonal space group $P\overline{6}m2$
(No.~187), with point group
$D_{3h}$~\cite{Bao2015,Tang2015Rb,Wang2015,Mu2018,Tang2015Cs}.
Their parallel $[(\mathrm{Cr}_6\mathrm{As}_6)]_\infty$ chains extend
along $c$ and consist of inner Cr and outer As tubes.
Alkali-metal ions separate neighboring chains, giving the structure
its quasi-1D character~[Fig.~\ref{fig:mo_construction}(a)].
The 6 Cr atoms in the primitive cell form two inequivalent
triangles at $z=0$ and $z=0.5$, denoted $\mathrm{I}$ and
$\mathrm{II}$, respectively. As shown by first-principles results\cite{Jiang2015,Wu2015Triplet,Xu2020}, the electronic states of $A_2$Cr$_3$As$_3$ near Fermi level $E_F$ are dominated by the Cr-3d$_{z^2}$ and Cr-3d$_{xy}$ orbitals. Therefore, the
MOs are constructed from these atomic-like
orbitals in each layer, with the local
$x$ axis pointing toward the triangle center and the local $z$ axis parallel to $c$.
The site indices $1,2,3$ refer to Cr$_1$--Cr$_3$ on triangle
$\ell=\mathrm{I}$ and Cr$_4$--Cr$_6$ on triangle $\ell=\mathrm{II}$
[Fig.~\ref{fig:mo_construction}(a)].
The three $d_{z^2}$ orbitals combine in phase to form the $C_3$-symmetric MO
\begin{equation}
|\mathrm{MO}_{z^2}^{\ell}\rangle
=\frac{1}{\sqrt{3}}
\left(
|d_{z^2,1}^{\ell}\rangle+
|d_{z^2,2}^{\ell}\rangle+
|d_{z^2,3}^{\ell}\rangle
\right).
\label{eq:mo_z2}
\end{equation} 
The three $d_{xy}$ orbitals form the $\mathrm{MO}_{xy,\pm}^{\ell}$ orbital doublet,
\begin{equation}
\begin{aligned}
|\mathrm{MO}_{xy,+}^{\ell}\rangle
&=\frac{1}{\sqrt{3}}
\left(
|d_{xy,1}^{\ell}\rangle+
\omega|d_{xy,2}^{\ell}\rangle+
\omega^2|d_{xy,3}^{\ell}\rangle
\right),\\
|\mathrm{MO}_{xy,-}^{\ell}\rangle
&=\frac{1}{\sqrt{3}}
\left(
|d_{xy,1}^{\ell}\rangle+
\omega^2|d_{xy,2}^{\ell}\rangle+
\omega|d_{xy,3}^{\ell}\rangle
\right),
\end{aligned}
\label{eq:mo_xy}
\end{equation}
where $\omega=e^{i2\pi/3}$.
The resulting $\mathrm{MO}_{xy,+}^{\ell}$ and
$\mathrm{MO}_{xy,-}^{\ell}$ are time-reversal partners
with opposite phase windings around the triangle. 
Under $D_{3h}$, the three MOs on each triangle transform according to
the one-dimensional $A_1^{\prime}$ and
two-dimensional $E^{\prime}$ irreducible representations.
We used the MOs on both Cr triangles [Fig.~\ref{fig:mo_construction}(b)--(h)]
to construct the 6-MO noninteracting tight-binding
Hamiltonian $H_0$ with the Wannier-function method~\cite{Mostofi2008Wannier90,Wang2006WannierInterpolation}.
In noncentrosymmetric \textit{A}$_2$Cr$_3$As$_3$, the MOs on
triangles $\mathrm{I}$ and $\mathrm{II}$ are symmetry-inequivalent. In centrosymmetric
\textit{A}Cr$_3$As$_3$ (\textit{A}=K, Rb, Cs)~\cite{Bao2015K133,Mu2017K133,Tang2015ACr,Liu2018Rb133}, the same MO construction method can also be applied, 
where inversion relates the two Cr triangles and makes their MOs symmetrically equivalent.

Once the MOs are constructed, the Coulomb interaction matrix elements can be evaluated directly by taking Coulomb integrals using expressions from Eqs.~\eqref{eq:mo_z2} and~\eqref{eq:mo_xy}:

\begin{equation}
\begin{aligned}
V^\ell_{pq;st}={}&\int d^3r\,d^3r'\,
w^*_p(\mathbf r)w^*_q(\mathbf r')\\
&\times W(\mathbf r-\mathbf r')
w_s(\mathbf r)w_t(\mathbf r'),
\end{aligned}
\label{eq:mo_coulomb_integral}
\end{equation}
where the indices $p,q,s,t$ label
the three MOs on Cr triangle $\ell=\mathrm{I},\mathrm{II}$
and $w_p$ denotes the Wannier function
constructed from $\left|\mathrm{MO}\right\rangle_p$.
Thus, the on-site MO Coulomb interactions contain not only atomic on-site terms, but also contributions from inter-site terms within 1 triangle. The inter-site terms across different triangles are not present in the on-site interaction terms by our construction. 

To take the screening into consideration, the Coulomb interaction kernel is assumed to take the Thomas--Fermi screened potential form:
$$W(\mathbf r)=e^2\exp(-|\mathbf r|/r_{\mathrm{s}})/
(4\pi\epsilon_0|\mathbf r|)$$
.

\subsection{Random-Phase Approximation Calculations}
We evaluate the noninteracting Green function of the 6-MO tight-binding Hamiltonian,
\[
G(\mathbf k,i\omega_n)
=\bigl[(i\omega_n+\mu)\mathbf{1}-H_0(\mathbf k)\bigr]^{-1},
\]
on a uniform $48\times48\times96$ $\mathbf k$ mesh.
The chemical potential is denoted by $\mu$, and $\mathbf{1}$ is the identity matrix in MO space.
The static bare susceptibility is given by~\cite{Wu2025RPA}
\begin{equation}
\begin{aligned}
\chi^0_{pq;st}(\mathbf q)
={}&-\frac{1}{\beta N_k}\sum_{\mathbf k,n}
G_{sp}(\mathbf k,i\omega_n)\\
&\times G_{qt}(\mathbf k+\mathbf q,i\omega_n),
\end{aligned}
\label{eq:bare_chi}
\end{equation}
where $p,q,s,t$ label the six MOs and $N_k$ is the number of $\mathbf k$ points.
The fermionic Matsubara frequencies are $\omega_n=(2n+1)\pi/\beta$, with $\beta=1/(k_{\mathrm B}T)$.
The frequency sum is evaluated using the intermediate-representation (IR) basis~\cite{PhysRevB.96.035147}.
The RPA spin and charge susceptibilities are obtained in matrix form as
\begin{equation}
\begin{aligned}
\chi^S(\mathbf q)
&=\bigl[\mathbf{1}-\chi^0(\mathbf q)U^S\bigr]^{-1}
\chi^0(\mathbf q),\\
\chi^C(\mathbf q)
&=\bigl[\mathbf{1}+\chi^0(\mathbf q)U^C\bigr]^{-1}
\chi^0(\mathbf q).
\end{aligned}
\label{eq:rpa_chi}
\end{equation}
In Eq.~\eqref{eq:rpa_chi}, matrix products and inverses are taken in the 36-dimensional orbital-pair space.
The spin- and charge-channel interaction matrices $U^S$ and $U^C$
are constructed from the intratriangle interactions parametrized in the Model column of Table~\ref{tab:mo_interactions}.
The local interactions among the three MOs on each Cr triangle are thus retained within the full 6-MO basis.

The effective spin-singlet and spin-triplet pairing vertices in the MO basis
are expressed in terms of the static RPA susceptibilities~\cite{Kubo2007,Hirschfeld_2011}:
\begin{equation}
\begin{aligned}
&V^{\mathrm{singlet}}
(\mathbf{k}'q,-\mathbf{k}'s;\mathbf{k}p,-\mathbf{k}t)
\\
&=\frac{1}{4}(3U^S+U^C)_{pq;st}
\\
&\quad+\Bigl\{
\frac{1}{4}\bigl[
3U^S\chi^S(\mathbf{k}'-\mathbf{k})U^S
\\
&\qquad\qquad
-U^C\chi^C(\mathbf{k}'-\mathbf{k})U^C
\bigr]_{pq;st}
+(\mathbf{k}p\leftrightarrow-\mathbf{k}t)
\Bigr\},
\end{aligned}
\label{eq:singlet_vertex}
\end{equation}
and
\begin{equation}
\begin{aligned}
&V^{\mathrm{triplet}}
(\mathbf{k}'q,-\mathbf{k}'s;\mathbf{k}p,-\mathbf{k}t)
\\
&=\frac{1}{4}(-U^S+U^C)_{pq;st}
\\
&\quad-\Bigl\{
\frac{1}{4}\bigl[
U^S\chi^S(\mathbf{k}'-\mathbf{k})U^S
\\
&\qquad\qquad
+U^C\chi^C(\mathbf{k}'-\mathbf{k})U^C
\bigr]_{pq;st}
-(\mathbf{k}p\leftrightarrow-\mathbf{k}t)
\Bigr\}.
\end{aligned}
\label{eq:triplet_vertex}
\end{equation}
The notation $(\mathbf{k}p\leftrightarrow-\mathbf{k}t)$ denotes exchange of the momenta and orbital indices of the two incoming electrons.

Projecting these vertices onto the Bloch eigenstates of $H_0$ gives the
band-basis pairing interaction $\Gamma^\nu_{ij}(\mathbf{k},\mathbf{k}')$,
where $\nu=\mathrm{singlet},\mathrm{triplet}$.
It describes scattering of a Cooper pair from $(\mathbf{k}',-\mathbf{k}')$
on FS sheet $j$ to $(\mathbf{k},-\mathbf{k})$ on sheet $i$.
The projection includes the momentum-dependent MO coefficients of the Bloch states,
which distinguish the orbital contributions of the two Cr triangles.
Different regions of a single FS sheet can therefore contribute to the pairing kernel through different orbital matrix elements.
The pairing eigenvalues and gap functions are obtained from the weak-coupling linearized gap equation,
\begin{equation}
\begin{aligned}
\lambda_\nu\Delta^\nu_i(\mathbf{k})
={}&-\frac{1}{V_{\mathrm{BZ}}}
\sum_j\oint_{\mathrm{FS}_j}
\frac{dS_{\mathbf{k}'}}{|\mathbf{v}_{F,j}(\mathbf{k}')|}
\\
&\times
\Gamma^\nu_{ij}(\mathbf{k},\mathbf{k}')
\Delta^\nu_j(\mathbf{k}'),
\end{aligned}
\label{eq:linearized_gap}
\end{equation}
where $V_{\mathrm{BZ}}$ is the BZ volume and
$\mathbf{v}_{F,j}(\mathbf{k})=\nabla_{\mathbf{k}}\varepsilon_j(\mathbf{k})$
is the Fermi velocity in units with $\hbar=1$.
The integral runs over FS sheet $j$, and the sum includes all sheets crossing the Fermi level.
The gap functions $\Delta^\nu_i(\mathbf{k})$ are classified according to the irreducible representations of the crystal point group $D_{3h}$.
The dimensionless eigenvalue $\lambda_\nu$ measures the pairing strength, and the largest positive eigenvalue identifies the leading pairing instability.

\begin{figure*}[tp]
\centering
\includegraphics[width=\textwidth]{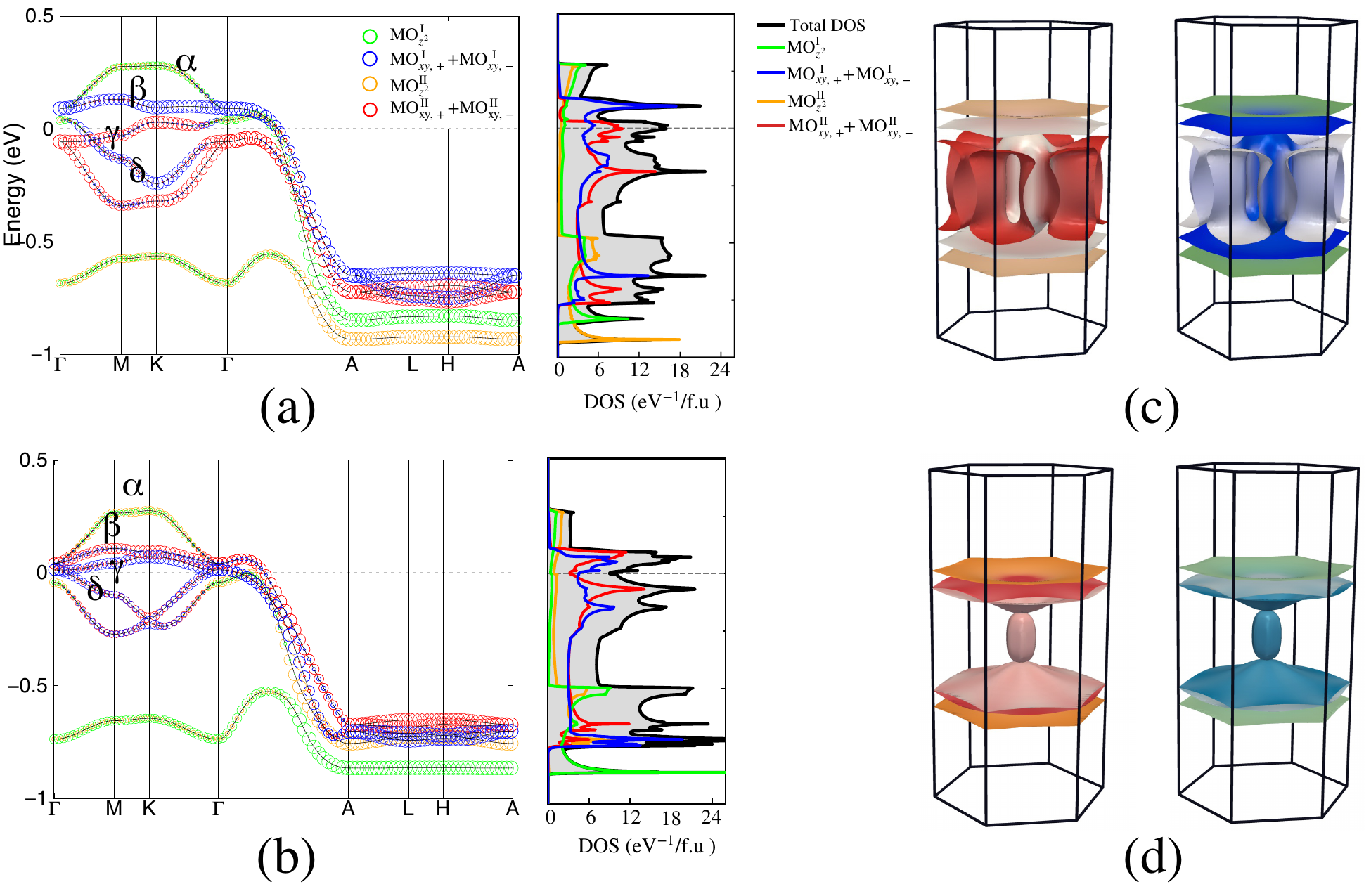}
\caption{MO-projected band structures, densities of states (DOS), and
Fermi surfaces of K$_2$Cr$_3$As$_3$ and Cs$_2$Cr$_3$As$_3$.
(a),(b) Band structures and DOS of K$_2$Cr$_3$As$_3$ and
Cs$_2$Cr$_3$As$_3$, respectively. 
The size of the circles represents the MO weight in each band.
Black and colored curves denote the total and MO-projected DOS,
respectively. The Fermi level is set to zero.
(c),(d) Fermi surfaces (FSs) of K$_2$Cr$_3$As$_3$ and Cs$_2$Cr$_3$As$_3$,
respectively.  In each panel, the left and right FSs show projections
onto the MOs of the upper ($\mathrm{II}$) and lower ($\mathrm I$)
Cr triangles, respectively.
In all panels, green, blue, orange, and red denote projections onto
$\mathrm{MO}_{z^2}^{\mathrm I}$,
$\mathrm{MO}_{xy,\pm}^{\mathrm I}$,
$\mathrm{MO}_{z^2}^{\mathrm{II}}$, and
$\mathrm{MO}_{xy,\pm}^{\mathrm{II}}$, respectively.}
\label{fig:mo_bands_fs}
\end{figure*}

\section{Electronic structure}
The 6-MO tight-binding Hamiltonians constructed from 
the symmetry-adapted MOs faithfully reproduce the 
density-functional-theory (DFT) band structures of
K$_2$Cr$_3$As$_3$ and Cs$_2$Cr$_3$As$_3$
[Figs.~\ref{fig:mo_bands_fs}(a),(b)].
The bands disperse strongly along $\Gamma$--$A$ but are comparatively
flat in the $k_z=0$ plane, reflecting the chain-like crystal structure.
In K$_2$Cr$_3$As$_3$, two quasi-1D FS sheets, $\alpha$ and $\beta$,
coexist with a 3D sheet, $\gamma$, consistent with earlier
DFT calculations~\cite{Jiang2015,Xu2020}.
Cs$_2$Cr$_3$As$_3$ retains the $\alpha$ and $\beta$ sheets, but the
$\gamma$ band no longer crosses $E_F$ in the $k_z=0$ plane;
an additional band forms a small zone-centre pocket~\cite{Xu2020}.

The MO projections reveal how the two Cr triangles contribute to
the band structure [Fig.~\ref{fig:mo_bands_fs}].
Strong hybridization along $c$ between $d_{z^2}$ orbitals on adjacent
Cr triangles gives rise to bonding and antibonding MO
bands~\cite{Zhong2015MOBands}.
In both K$_2$Cr$_3$As$_3$ and Cs$_2$Cr$_3$As$_3$, these bands have
predominantly $\mathrm{MO}_{z^2}$ character from both Cr triangles
$\mathrm{I}$ and $\mathrm{II}$ and lie around
$E-E_F=-0.6$ and $0.2$~eV, respectively, in the $k_z=0$ plane.
The $d_{xy}$-derived bands show a more pronounced dependence 
on the alkali-metal species. In K$_2$Cr$_3$As$_3$, bands dominated by
$\mathrm{MO}_{xy,\pm}^{\mathrm I}$ and
$\mathrm{MO}_{xy,\pm}^{\mathrm{II}}$ are largely separated in energy,
with distinct peaks in the projected density of states (DOS)
[Fig.~\ref{fig:mo_bands_fs}(a)].
These bands exhibit a Dirac-like crossing near $E_F$ along
$\Gamma$--M, across which the dominant MO character of the
$\gamma$ band changes. On the connected 3D $\gamma$ sheet, the lower-triangle
$\mathrm{MO}_{xy,\pm}^{\mathrm I}$ doublet dominates the zone-centre regions
(near $\Gamma$), whereas the upper-triangle $\mathrm{MO}_{xy,\pm}^{\mathrm{II}}$
doublet dominates the zone-corner regions (near K) [Fig.~\ref{fig:mo_bands_fs}(c)].

In Cs$_2$Cr$_3$As$_3$, the two sets of $\mathrm{MO}_{xy,\pm}$ 
projections overlap more strongly in both the band structure and the DOS
[Fig.~\ref{fig:mo_bands_fs}(b)]. The ordering of their main DOS peaks 
near $E_F$ is also reversed.
The $\mathrm{MO}_{xy,\pm}^{\mathrm{II}}$ peak lies below the
$\mathrm{MO}_{xy,\pm}^{\mathrm I}$ peak in K$_2$Cr$_3$As$_3$,
but above it in Cs$_2$Cr$_3$As$_3$.
This change is accompanied by a redistribution of MO character
among the FS sheets. In K$_2$Cr$_3$As$_3$, the upper-triangle
$\mathrm{MO}_{xy,\pm}^{\mathrm{II}}$ weight is concentrated in the zone-corner
regions of the 3D $\gamma$ sheet. In Cs$_2$Cr$_3$As$_3$, it lies mainly
on the quasi-1D sheets
[Figs.~\ref{fig:mo_bands_fs}(c),(d)].
Below, we examine how these differences in FS geometry and MO
character affect magnetic fluctuations and the competition
between superconducting pairing states.

\section{General Susceptibility}
Table~\ref{tab:mo_interactions} lists the local MO interactions
obtained from Eq.~\eqref{eq:mo_coulomb_integral}. The local intraorbital repulsion,
interorbital repulsion, exchange and  pair-hopping are denoted by 
$U_p=V^\ell_{pp;pp}$, $U'_{pq}=V^\ell_{pq;pq}$,  $J_{pq}=V^\ell_{pq;qp}$ 
and $J'_{pp;qs}=V^\ell_{pp;qs}$, respectively. The pair-hopping process  
is restricted to two channels: 
(i) two electrons in  $\mathrm{MO}_{z^2}^{\ell}$ scatter into one electron in
each of $\mathrm{MO}_{xy,+}^{\ell}$ and $\mathrm{MO}_{xy,-}^{\ell}$;
(ii) two electrons in $\mathrm{MO}_{xy,\pm}^{\ell}$ scatter into one electron in
$\mathrm{MO}_{z^2}^{\ell}$ and the other in $\mathrm{MO}_{xy,\mp}^{\ell}$.
In the MO phase convention of Eqs.~\eqref{eq:mo_z2} and
\eqref{eq:mo_xy}, the pair-hopping matrix elements for channels (i) and (ii)
are real and purely imaginary, respectively.
The imaginary part for channel (ii) is listed in the last row of
Table~\ref{tab:mo_interactions}.
The bare intraorbital repulsion is 6.16 eV for $\mathrm{MO}_{z^2}^{\mathrm I}$
and 5.21 eV for $\mathrm{MO}_{xy,\pm}^{\mathrm I}$,  
revealing an orbital dependence of the local Coulomb interaction.
The exchange interaction between $\mathrm{MO}_{xy,+}^{\ell}$ and $\mathrm{MO}_{xy,-}^{\ell}$
is substantially larger than the exchange interaction between $\mathrm{MO}_{z^2}^{\ell}$ 
and $\mathrm{MO}_{xy,\mp}^{\ell}$ particularly at the bare level. 
Screening reduces all interaction strengths, albeit to different extents 
for intraorbital repulsion, interorbital repulsion, exchange, and pair-hopping.

The directly evaluated Coulomb matrix elements provide a microscopic benchmark 
for the interaction parametrization used in Refs.~\cite{Wu2015Triplet,Zhang2016SixBand,Zhang2019Singlet}.
To parametrize the intratriangle interactions, we express the three MOs on each
triangle in a real, atomic-like basis,
\begin{equation}
\begin{aligned}
|d_{z^2}^{A_1^{\prime},\ell}\rangle
&=|\mathrm{MO}_{z^2}^{\ell}\rangle,\\
|d_{xy}^{E^{\prime},\ell}\rangle
&=\frac{1}{\sqrt{2}}\left(
|\mathrm{MO}_{xy,+}^{\ell}\rangle+
|\mathrm{MO}_{xy,-}^{\ell}\rangle\right),\\
|d_{x^2-y^2}^{E^{\prime},\ell}\rangle
&=\frac{-\mathrm{i}}{\sqrt{2}}\left(
|\mathrm{MO}_{xy,+}^{\ell}\rangle-
|\mathrm{MO}_{xy,-}^{\ell}\rangle\right).
\end{aligned}
\label{eq:mo_real_basis}
\end{equation}
Imposing the rotationally invariant Kanamori relations in
this basis reduces the interaction to two independent parameters, $U_{\mathrm{MO}}$
and $J_{\mathrm{MO}}$.
Transforming this interaction back to the complex MO basis gives the
expressions in the last column of Table~\ref{tab:mo_interactions}.
These expressions approximately reproduce the principal repulsion
and exchange terms at $r_{\mathrm{s}}=0.2$~\AA, although the agreement depends on the screening 
length. The model retains the real pair-hopping term but omits the
additional purely imaginary term, whose inclusion does not change the leading
pairing symmetries in the K$_2$Cr$_3$As$_3$ phase diagram. For the subsequent RPA and
gap equation calculations, we adopt this two-parameter parametrization as a reference model 
to examine how the distinct MO electronic structures affect the pairing competition.
It should be noted that this parametrization reduces the number of independent interaction parameters 
while retaining all 6 MOs and separate local interaction terms for the two inequivalent Cr triangles.

\begin{table}[tbp]
\caption{Local MO interactions (eV) of K$_2$Cr$_3$As$_3$ 
within the Thomas--Fermi approximation for different screening lengths $r_{\mathrm{s}}$.
In the following, $p_1$, $p_2$, and $p_3$ denote
$\mathrm{MO}_{z^2}^{\ell}$,
$\mathrm{MO}_{xy,+}^{\ell}$, and
$\mathrm{MO}_{xy,-}^{\ell}$, respectively.
The last column lists the interaction parameters obtained by
transforming the rotationally invariant Kanamori model 
from the real, atomic-like basis to the complex MO basis used here.
}
\label{tab:mo_interactions}
\begin{ruledtabular}
\begin{tabular}{lcccc}
Term & Bare & $0.4$~\AA & $0.2$~\AA & Model\\
\hline
$U_{p_1}$ & 6.16 & 0.70 & 0.29 & $U_{\mathrm{MO}}$\\
$U_{p_2}=U_{p_3}=U'_{p_2p_3}$ & 5.21 & 0.53 & 0.22 & $U_{\mathrm{MO}}-J_{\mathrm{MO}}$\\
$U'_{p_1p_2}=U'_{p_1p_3}$ & 5.44 & 0.46 & 0.16 & $U_{\mathrm{MO}}-2J_{\mathrm{MO}}$\\
$J_{p_2p_3}$ & 1.17 & 0.36 & 0.17 & $2J_{\mathrm{MO}}$\\
$J_{p_1p_2}=J_{p_1p_3}$ & 0.26 & 0.13 & 0.08 & $J_{\mathrm{MO}}$\\
$\operatorname{Im}[J'_{p_2p_2;p_3p_1}]$ & 0.39 & 0.13 & 0.06 & $0$\\
\end{tabular}
\end{ruledtabular}
\end{table}

\begin{figure*}[tp]
\centering
\includegraphics[width=\textwidth]{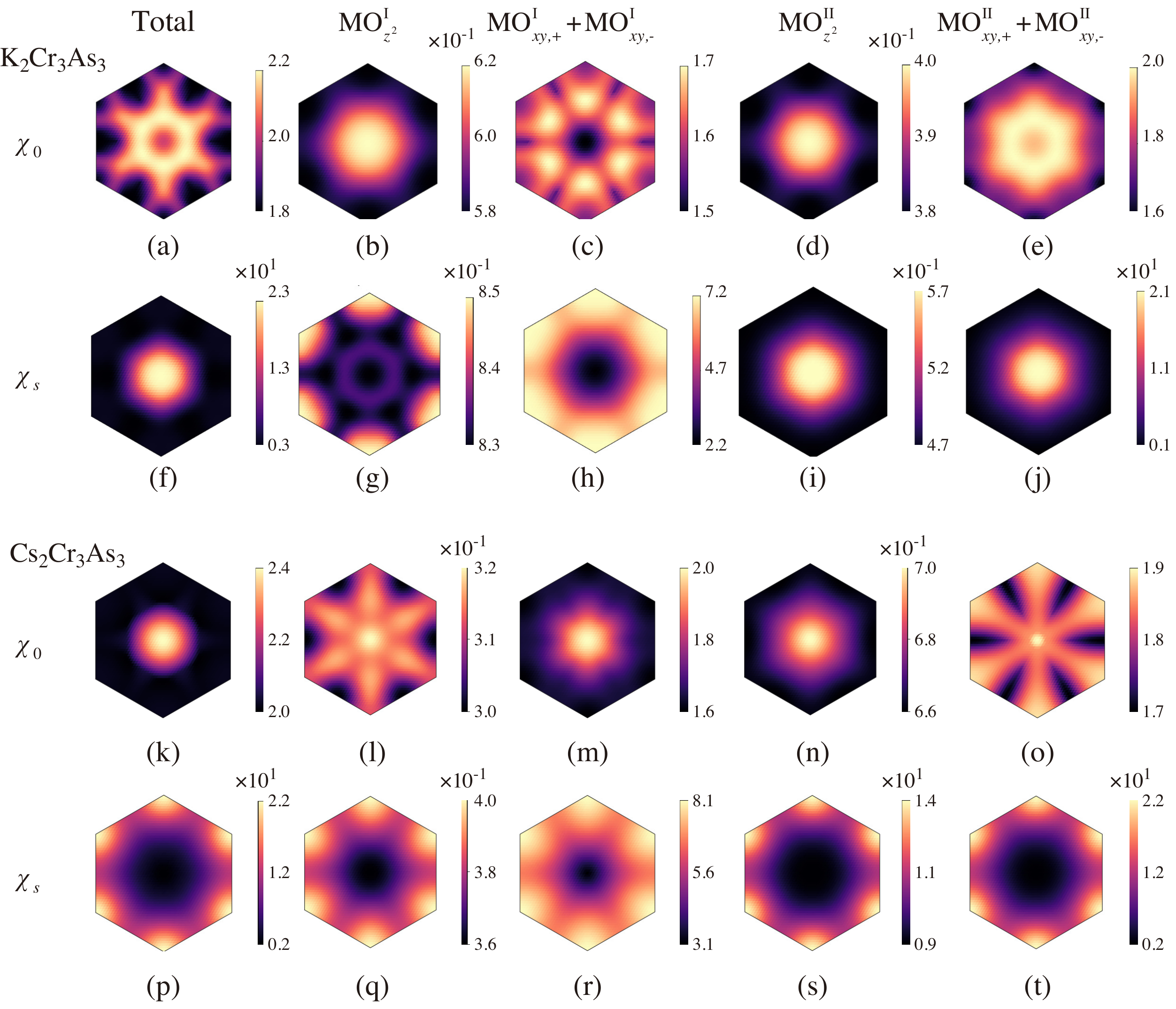}
\caption{Momentum dependence of the static spin susceptibility
in the $q_z=0$ plane for (a)--(j) K$_2$Cr$_3$As$_3$
and (k)--(t) Cs$_2$Cr$_3$As$_3$.
For each compound, the upper row shows the bare susceptibility
at $U_{\mathrm{MO}}=0$, and the lower row shows the RPA
response at $U_{\mathrm{MO}}=0.35$~eV,
$J_{\mathrm{MO}}/U_{\mathrm{MO}}=0.30$.
The first column shows the largest eigenvalue of the
susceptibility matrix in the 6-MO basis.
The remaining columns show the largest eigenvalues of
submatrices restricted to, from left to right,
$\mathrm{MO}_{z^2}^{\mathrm{I}}$,
$\mathrm{MO}_{xy,\pm}^{\mathrm{I}}$,
$\mathrm{MO}_{z^2}^{\mathrm{II}}$, and
$\mathrm{MO}_{xy,\pm}^{\mathrm{II}}$.
Their largest eigenvalues characterize the 
strongest response within each subspace.}
\label{fig:mo_spin_chi}
\end{figure*}

The local interaction Hamiltonian reads
\begin{equation}
\begin{aligned}
H_{\mathrm{int}}=\sum_{\ell}\Biggl\{&
\sum_p U_p\,n_{\ell p\uparrow}n_{\ell p\downarrow}
+\sum_{p<q}U'_{pq}\,n_{\ell p}n_{\ell q}\\
&+\sum_{\substack{p<q\\\sigma,\sigma'}}
J_{pq}\,
d^\dagger_{\ell p\sigma}d^\dagger_{\ell q\sigma'}
d_{\ell p\sigma'}d_{\ell q\sigma}\\
&+J_{\mathrm{MO}}\Bigl[
d^\dagger_{\ell p_1\uparrow}d^\dagger_{\ell p_1\downarrow}
d_{\ell p_3\downarrow}d_{\ell p_2\uparrow}\\
&\qquad+
d^\dagger_{\ell p_1\uparrow}d^\dagger_{\ell p_1\downarrow}
d_{\ell p_2\downarrow}d_{\ell p_3\uparrow}
+\mathrm{H.c.}\Bigr]\Biggr\},
\end{aligned}
\label{eq:mo_model_interaction}
\end{equation}
where $d_{\ell p\sigma}$ annihilates an electron with spin
$\sigma$ in MO $p$ on Cr triangle $\ell$,
$n_{\ell p\sigma}=d^\dagger_{\ell p\sigma}d_{\ell p\sigma}$
and $n_{\ell p}=\sum_\sigma n_{\ell p\sigma}$.
The values of $U_p$, $U'_{pq}$, and $J_{pq}$ are specified
in the Model column of Table~\ref{tab:mo_interactions},
leaving only $U_{\mathrm{MO}}$ and $J_{\mathrm{MO}}$
as independent parameters.  
The last term describes pair-hopping channel (i) introduced above.
The present reference model omits explicit intertriangle Coulomb terms 
but retains intertriangle hybridization in $H_0$.

The dominant magnetic fluctuations are characterized by the
largest eigenvalue and corresponding eigenmode of
susceptibilities in Eq.~\eqref{eq:bare_chi} and Eq.~\eqref{eq:rpa_chi}. 
The RPA results in Fig.~\ref{fig:mo_spin_chi}
and Table~\ref{tab:spin_modes} are evaluated at
$J_{\mathrm{MO}}/U_{\mathrm{MO}}=0.30$.
This choice of interaction ratio is motivated by
the screened intraorbital repulsion and exchange terms at
$r_{\mathrm{s}}=0.2$~\AA\ in Table~\ref{tab:mo_interactions}.
The same ratio is also held fixed in the subsequent pairing calculations
as a function of $U_{\mathrm{MO}}$.
The superconducting phase diagrams are obtained by varying both
$U_{\mathrm{MO}}$ and $J_{\mathrm{MO}}/U_{\mathrm{MO}}$.

\begin{table}[tbp]
\caption{MO composition of the leading eigenmodes $v_{\max}$ of the
bare $\chi^0$ and RPA $\chi^S$ in K$_2$Cr$_3$As$_3$ and
Cs$_2$Cr$_3$As$_3$ at $q_z=0$.
For $\chi^S$, $U_{\mathrm{MO}}=0.35$~eV and
$J_{\mathrm{MO}}/U_{\mathrm{MO}}=0.30$.
For the MO-resolved analysis, the 6 MOs are grouped into
four orbital channels: $G_1$ ($\mathrm{MO}_{z^2}^{\mathrm I}$),
$G_2$ ($\mathrm{MO}_{xy,+}^{\mathrm I},\mathrm{MO}_{xy,-}^{\mathrm I}$),
$G_3$ ($\mathrm{MO}_{z^2}^{\mathrm{II}}$), and
$G_4$ ($\mathrm{MO}_{xy,+}^{\mathrm{II}},\mathrm{MO}_{xy,-}^{\mathrm{II}}$).
For normalized $v_{\max}$,
$w_{IJ}=\sum_{p\in G_I,q\in G_J}|v_{\max,pq}|^2$.
The intertriangle weight is 
$w_{\mathrm{inter}}=\sum_{I=1}^{2}\sum_{J=3}^{4}(w_{IJ}+w_{JI})$.
Other denotes $w_{12}+w_{21}+w_{34}+w_{43}$.}
\label{tab:spin_modes}
\setlength{\tabcolsep}{3pt}
\begin{ruledtabular}
\begin{tabular}{lccccccc}
$\mathbf q$ & $\lambda_{\max}$ & \multicolumn{6}{c}{Weight (\%)}\\
& & $w_{11}$ & $w_{22}$ &
$w_{33}$ & $w_{44}$ & $w_{\mathrm{inter}}$ & Other\\
\hline
\multicolumn{8}{c}{K$_2$Cr$_3$As$_3$: bare $\chi^0$}\\
$\Gamma$ & 1.96 & 0.00 & 0.32 & 0.00 & 94.53 & 5.15 & 0.00\\
M & 1.88 & 0.00 & 22.97 & 0.00 & 5.55 & 62.86 & 8.62\\
K & 1.89 & 0.00 & 0.11 & 0.00 & 60.07 & 39.01 & 0.81\\
\hline
\multicolumn{8}{c}{K$_2$Cr$_3$As$_3$: RPA $\chi^S$}\\
$\Gamma$ & 19.56 & 0.05 & 0.28 & 0.40 & 98.97 & 0.30 & 0.00\\
M & 6.52 & 1.61 & 95.43 & 0.05 & 0.98 & 1.24 & 0.69\\
K & 7.11 & 1.96 & 96.17 & 0.09 & 0.37 & 1.41 & 0.00\\
\hline

\multicolumn{8}{c}{Cs$_2$Cr$_3$As$_3$: bare $\chi^0$}\\
$\Gamma$ & 2.39 & 0.00 & 14.48 & 0.00 & 18.15 & 67.37 & 0.00\\
M & 2.04 & 0.00 & 0.51 & 0.00 & 53.19 & 43.62 & 2.67\\
K & 2.05 & 0.02 & 19.57 & 0.10 & 54.29 & 26.02 & 0.00\\
\hline
\multicolumn{8}{c}{Cs$_2$Cr$_3$As$_3$: RPA $\chi^S$}\\
$\Gamma$ & 3.62 & 0.00 & 29.13 & 0.00 & 63.82 & 6.31 & 0.73\\
M & 12.64 & 0.01 & 0.31 & 2.25 & 93.17 & 2.98 & 1.29\\
K & 21.30 & 0.04 & 2.69 & 2.42 & 91.77 & 3.08 & 0.00\\
\end{tabular}
\end{ruledtabular}
\end{table}

Previous RPA calculations in an atomic-orbital basis found that
interactions enhance the spin susceptibility and suppress the
charge susceptibility in \textit{A}$_2$Cr$_3$As$_3$~\cite{Xu2020}.
We therefore focus on the bare and spin susceptibilities in the
MO basis [Fig.~\ref{fig:mo_spin_chi}].
In the $q_z=0$ plane, the largest eigenvalue of $\chi^0$ 
varies only weakly with momentum in
both K$_2$Cr$_3$As$_3$ and Cs$_2$Cr$_3$As$_3$
[Figs.~\ref{fig:mo_spin_chi}(a),(k)].
At $U_{\mathrm{MO}}=0.35$~eV, the two compounds develop distinct
magnetic responses. K$_2$Cr$_3$As$_3$ exhibits a pronounced
$\Gamma$ peak, whereas Cs$_2$Cr$_3$As$_3$ is enhanced near K
[Figs.~\ref{fig:mo_spin_chi}(f),(p)]. This contrast between
FM and finite-momentum fluctuations is consistent with the
earlier atomic-orbital calculations~\cite{Xu2020}.

The eigenmode analysis in Table~\ref{tab:spin_modes} shows a substantial
reduction in intertriangle weight $w_{\mathrm{inter}}$ from the bare
susceptibility $\chi^0$ to the RPA spin susceptibility $\chi^S$ at
$U_{\mathrm{MO}}=0.35$~eV and $J_{\mathrm{MO}}/U_{\mathrm{MO}}=0.30$.
This reduction occurs at $\Gamma$, M, and K in both compounds.
In K$_2$Cr$_3$As$_3$, the upper-triangle
$\mathrm{MO}_{xy,\pm}^{\mathrm{II}}$ orbital doublet dominates the FM response at
$\Gamma$, while the lower-triangle $\mathrm{MO}_{xy,\pm}^{\mathrm I}$
orbital doublet dominates the weaker finite-momentum responses at M and K.
In Cs$_2$Cr$_3$As$_3$, the leading RPA eigenmodes at M and K concentrate
on the upper-triangle $\mathrm{MO}_{xy,\pm}^{\mathrm{II}}$ orbital doublet,
with larger susceptibility eigenvalues than at $\Gamma$.
Thus, the strongest RPA eigenmode in each compound is dominated
by the upper-triangle $\mathrm{MO}_{xy,\pm}^{\mathrm{II}}$ orbital doublet,
but occurs at $\Gamma$ in
K$_2$Cr$_3$As$_3$ and at K in Cs$_2$Cr$_3$As$_3$.

To examine this contrast throughout the $q_z=0$ plane,
we project the bare susceptibility $\chi^0(\mathbf q)$ and the
RPA spin susceptibility $\chi^S(\mathbf q)$ in the 6-MO basis
onto the four MO channels defined in
Table~\ref{tab:spin_modes}.
The largest eigenvalue of each projected susceptibility
characterizes the strongest response within that channel
[Fig.~\ref{fig:mo_spin_chi}].
For the bare susceptibility $\chi^0$, the upper- and lower-triangle
$\mathrm{MO}_{xy,\pm}$ channels are comparable in magnitude
in both compounds, yet their momentum preferences are reversed
between the materials. Specifically, the bare susceptibility of the upper-triangle
$\mathrm{MO}_{xy,\pm}^{\mathrm{II}}$ channel weakly favors
$\Gamma$ in K$_2$Cr$_3$As$_3$ but finite momenta
in Cs$_2$Cr$_3$As$_3$ [Figs.~\ref{fig:mo_spin_chi}(e),(o)],
whereas for the lower-triangle $\mathrm{MO}_{xy,\pm}^{\mathrm I}$
channel, the bare susceptibility exhibits the opposite trend [Figs.~\ref{fig:mo_spin_chi}(c),(m)]. 
Turning to the RPA spin susceptibility $\chi^S$ 
at $U_{\mathrm{MO}}=0.35$~eV and $J_{\mathrm{MO}}/U_{\mathrm{MO}}=0.30$,
the upper-triangle $\mathrm{MO}_{xy,\pm}^{\mathrm{II}}$ channel
develops a pronounced $\Gamma$ peak in K$_2$Cr$_3$As$_3$,
while its strongest enhancement occurs near K in Cs$_2$Cr$_3$As$_3$
[Figs.~\ref{fig:mo_spin_chi}(j),(t)]. By contrast,
the RPA susceptibility of the lower-triangle
$\mathrm{MO}_{xy,\pm}^{\mathrm I}$ channel is only slightly enhanced
near the Brillouin-zone (BZ) boundary in both compounds [Figs.~\ref{fig:mo_spin_chi}(h),(r)],
and the $\mathrm{MO}_{z^2}^{\ell}$ channels remain substantially weaker.
Thus, for these interaction parameters, the upper-triangle
$\mathrm{MO}_{xy,\pm}^{\mathrm{II}}$ channel dominates the RPA
spin response at $\Gamma$ in K$_2$Cr$_3$As$_3$ and near K in Cs$_2$Cr$_3$As$_3$,
consistent with the eigenmode analysis.

\begin{figure*}[tp]
\centering
\includegraphics[width=\textwidth]{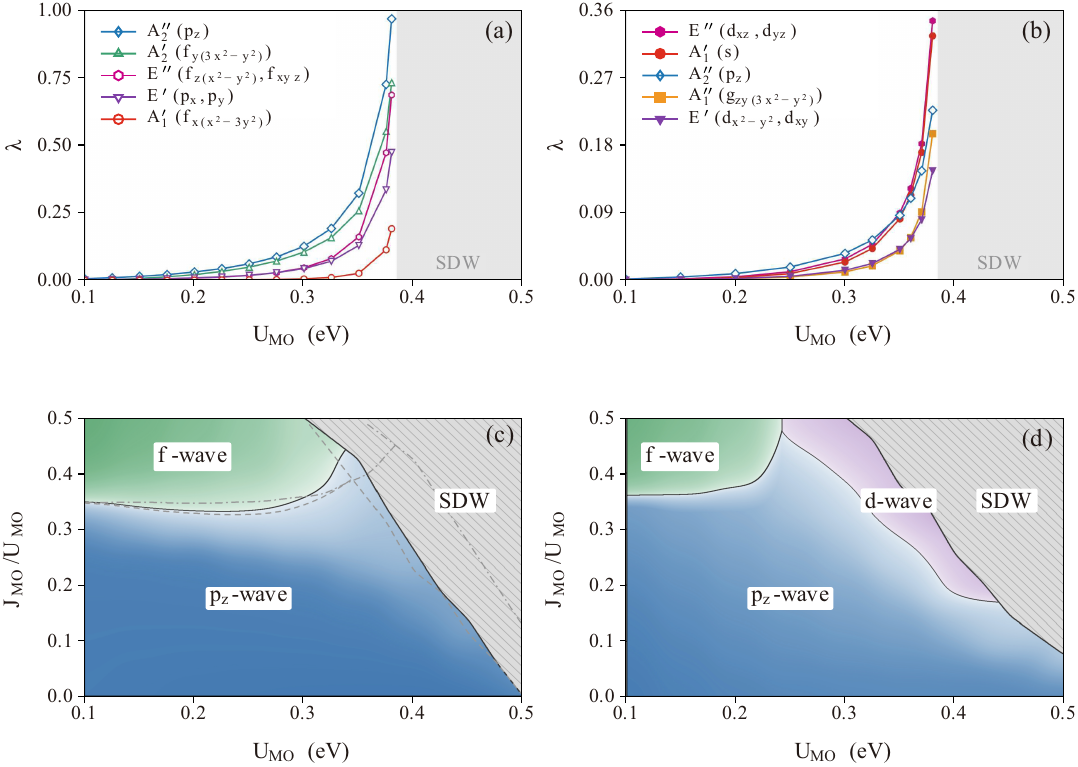}
\caption{Superconducting pairing symmetry and phase diagrams
of K$_2$Cr$_3$As$_3$ and Cs$_2$Cr$_3$As$_3$.
(a),(b) Pairing eigenvalues as functions of $U_{\mathrm{MO}}$
at $J_{\mathrm{MO}}/U_{\mathrm{MO}}=0.30$ for K$_2$Cr$_3$As$_3$
and Cs$_2$Cr$_3$As$_3$, respectively.
Open and filled symbols denote spin-triplet and spin-singlet
states, respectively.
(c),(d) Superconducting phase diagrams of K$_2$Cr$_3$As$_3$ 
and Cs$_2$Cr$_3$As$_3$, respectively, 
as functions of $U_{\mathrm{MO}}$ and $J_{\mathrm{MO}}/U_{\mathrm{MO}}$.
The $p_z$, $f_{y(3x^2-y^2)}$, and $(d_{xz},d_{yz})$ states
belong to $A_2''$, $A_2'$, and $E''$ of $D_{3h}$, respectively.
Gray shading indicates the magnetic instability
of the paramagnetic RPA solution, labeled SDW (spin-density wave).
In (c), the gray dashed and dash-dotted phase boundaries are
calculated using modified tight-binding Hamiltonians, whose band
dispersions near $E_F$ are adjusted to selectively remove the
zone-centre regions of the $\gamma$ sheet and the quasi-1D sheets,
respectively [Fig.~\ref{fig:fs_controls}(a)].}
\label{fig:pairing_competition}
\end{figure*}

\Needspace{14\baselineskip}
\section{Superconducting pairing symmetry}
To examine how the distinct magnetic responses of the two compounds
influence superconducting pairing, we solve the linearized gap equation
[Eq.~\eqref{eq:linearized_gap}] in the singlet and triplet channels.
At $J_{\mathrm{MO}}/U_{\mathrm{MO}}=0.30$, the pairing eigenvalues
[Figs.~\ref{fig:pairing_competition}(a),(b)] show that both compounds favor
the $A_2''$ $p_z$ state at weak interactions.
In K$_2$Cr$_3$As$_3$, this state remains leading throughout the
calculated paramagnetic range, and the subleading
states are also spin triplets. In Cs$_2$Cr$_3$As$_3$,
several singlet states compete with $p_z$ 
even before the leading symmetry changes.
With increasing $U_{\mathrm{MO}}$, the $E''$ $(d_{xz},d_{yz})$
eigenvalue grows more rapidly and overtakes that of $p_z$;
the $A_1'$ $s$-wave eigenvalue remains a close competitor 
near the magnetic instability. The phase diagrams show that
this distinction persists beyond
the fixed-ratio ($J_{\mathrm{MO}}/U_{\mathrm{MO}}=0.30$)
comparison [Figs.~\ref{fig:pairing_competition}(c),(d)].
In K$_2$Cr$_3$As$_3$, $p_z$ gives way to the triplet
$f_{y(3x^2-y^2)}$ state at larger $J_{\mathrm{MO}}/U_{\mathrm{MO}}$,
consistent with earlier 3- and 6-band RPA
studies~\cite{Wu2015Triplet,Zhou2017ThreeMO,Zhang2016SixBand}.
The leading instability, therefore, is a triplet over 
the entire parameter range explored. Cs$_2$Cr$_3$As$_3$ shares the
low-$U_{\mathrm{MO}}$ $p_z$ and $f$ regions, but additionally
develops a singlet $d$ region adjacent to the magnetic instability.

\begin{figure*}[tp]
\centering
\includegraphics[width=\textwidth]{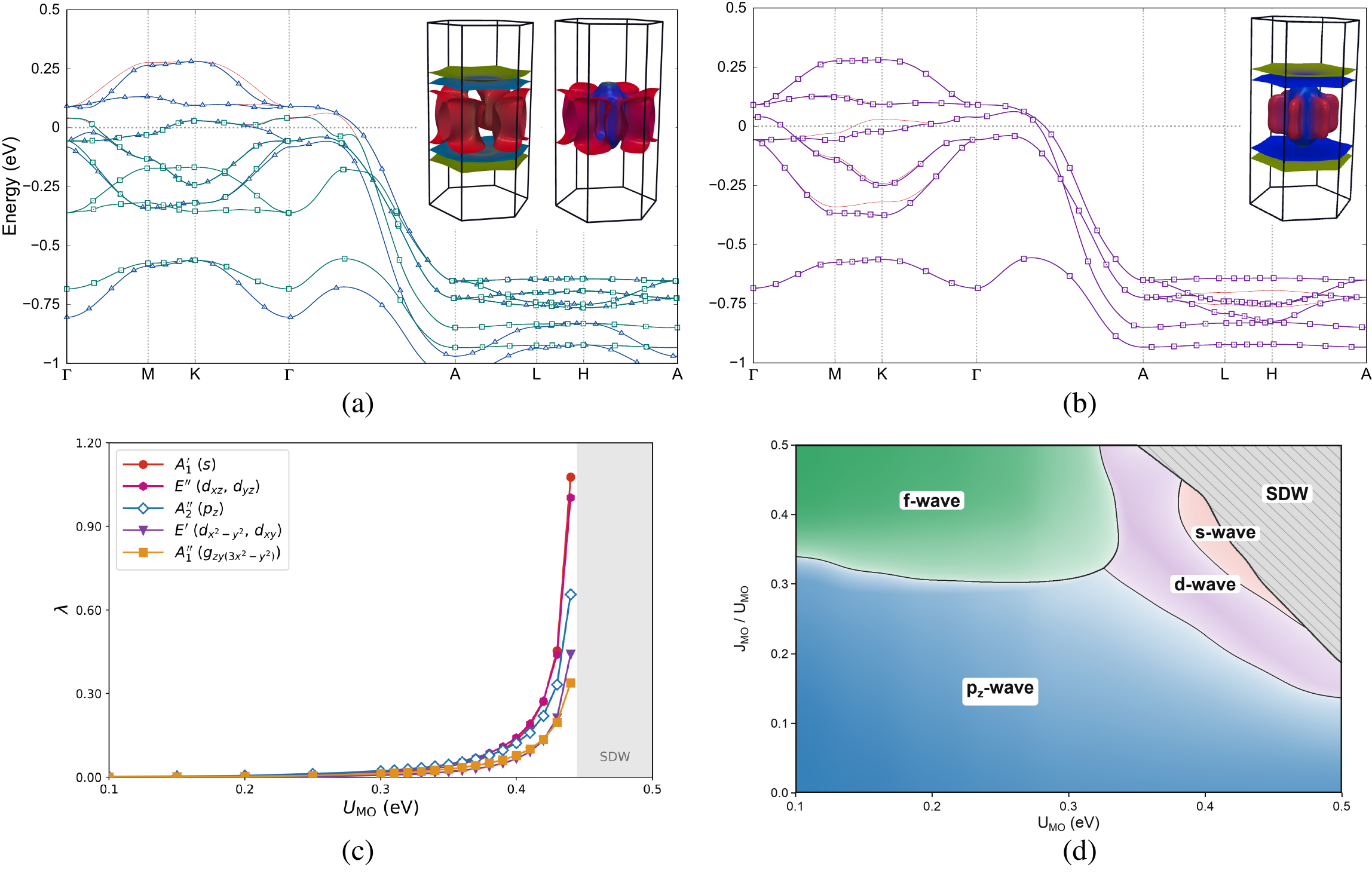}
\caption{Band structures and superconducting pairing in modified
tight-binding models of K$_2$Cr$_3$As$_3$.
(a) Band dispersions after removal of the zone-centre regions of the $\gamma$
sheet (blue open triangles) or the quasi-1D sheets (green open squares).
The left and right insets show the corresponding FSs.
Their phase boundaries appear in Fig.~\ref{fig:pairing_competition}(c)
as gray dashed and dash-dotted lines, respectively.
(b) Band dispersions after removal of the zone-corner regions of the $\gamma$
sheet (purple open squares). The inset shows the remaining FS.
Red lines in (a),(b) show the band dispersions of K$_2$Cr$_3$As$_3$.
The Fermi level is held fixed during these modifications,
and the band energies are referenced to $E_F$.
(c) Pairing eigenvalues for the model in (b) as functions of
$U_{\mathrm{MO}}$ at $J_{\mathrm{MO}}/U_{\mathrm{MO}}=0.30$.
Open and filled symbols denote spin-triplet and spin-singlet
states, respectively.
(d) Superconducting phase diagram for the same model.
Gray shading denotes the magnetic instability (SDW).}
\label{fig:fs_controls}
\end{figure*}

To identify the dominant pair-scattering processes, we resolve
the pairing strength into intra- and intersheet
contributions~\cite{Maier2009GapAnisotropy}.
\begin{widetext}
For an eigenfunction of Eq.~\eqref{eq:linearized_gap},
$\lambda_\nu=\sum_{ij}\lambda_{ij}^\nu$, with
\begin{equation}
\lambda_{ij}^\nu=-\frac{1}{V_{\mathrm{BZ}}}
\frac{\displaystyle
\oint_{\mathrm{FS}_i}\frac{dS_{\mathbf k}}{|\mathbf v_{F,i}(\mathbf k)|}
\oint_{\mathrm{FS}_j}\frac{dS_{\mathbf k'}}{|\mathbf v_{F,j}(\mathbf k')|}
[\Delta_i^\nu(\mathbf k)]^*
\Gamma_{ij}^\nu(\mathbf k,\mathbf k')\Delta_j^\nu(\mathbf k')}
{\displaystyle\sum_i\oint_{\mathrm{FS}_i}
\frac{dS_{\mathbf k}}{|\mathbf v_{F,i}(\mathbf k)|}
|\Delta_i^\nu(\mathbf k)|^2}.
\label{eq:band_resolved_lambda}
\end{equation}
\end{widetext}
The diagonal terms describe intrasheet pair scattering, and
the combined intersheet contribution is
$\lambda_{ij}^\nu+\lambda_{ji}^\nu$ for $i\ne j$.
Table~\ref{tab:fs_pairing} shows that the $p_z$ pairing strength
in K$_2$Cr$_3$As$_3$ is overwhelmingly dominated by intrasheet
scattering on the 3D $\gamma$ sheet.
Pair scattering between $\gamma$ and the quasi-1D sheets is
much weaker, while contributions confined to the quasi-1D
sheets are negligible.

\begin{table}[tbp]
\caption{Contributions of intra- and intersheet pair
scattering in K$_2$Cr$_3$As$_3$ at $U_{\mathrm{MO}}=0.35$~eV
and $J_{\mathrm{MO}}/U_{\mathrm{MO}}=0.30$.
The $p_z$-wave state in K$_2$Cr$_3$As$_3$ 
is compared with the $d$-wave state of the modified model 
with the zone-corner regions of the $\gamma$ sheet removed~[Fig.~\ref{fig:fs_controls}(b)].
Each column is normalized to the total pairing eigenvalue of the corresponding state,
$\lambda_\nu=\sum_{i j} \lambda_{i j}^\nu$.
Intersheet contributions include both $\lambda_{ij}^{\nu}$
and $\lambda_{ji}^{\nu}$.
For $d$-wave pairing, we average the contributions over 
the two degenerate $E''$ components, $d_{xz}$ and $d_{yz}$.
The FS labels follow Fig.~\ref{fig:mo_bands_fs}(c) and are
retained for the corresponding bands after the modification.}
\label{tab:fs_pairing}
\begin{ruledtabular}
\begin{tabular}{lcc}
Scattering channel  & $p_z$-wave (\%) & $d$-wave (\%)\\
\hline
$\gamma$--$\gamma$ & 98.40 & 0.305\\
$\gamma$--$\beta$ & 1.42 & 4.24\\
$\gamma$--$\alpha$ & 0.080 & 0.081\\
$\beta$--$\beta$ & 0.085 & 95.08\\
$\beta$--$\alpha$ & 0.011 & 0.287\\
$\alpha$--$\alpha$ & $<0.01$ & $<0.01$\\
\end{tabular}
\end{ruledtabular}
\end{table}

We therefore examine the role of individual FS regions 
by selectively modifying the K$_2$Cr$_3$As$_3$ tight-binding Hamiltonian 
while keeping the Fermi level fixed and preserving the crystal symmetry. 
For each modified FS, we recalculate the RPA susceptibilities and solve 
the gap equation. Removing either the zone-centre regions of the $\gamma$ sheet or the quasi-1D sheets
[Fig.~\ref{fig:fs_controls}(a)] changes the phase boundaries
but retains the triplet $p_z$ and $f$ regions
[Fig.~\ref{fig:pairing_competition}(c)].
Both modifications preserve the zone-corner regions of the $\gamma$ sheet.
Removing these regions
[Fig.~\ref{fig:fs_controls}(b)] strongly suppresses
the FM response.
At $U_{\mathrm{MO}}=0.35$~eV and
$J_{\mathrm{MO}}/U_{\mathrm{MO}}=0.30$, the largest
spin susceptibility eigenvalue at $\Gamma$ decreases from
19.56 to 2.90, whereas those at M and K change only modestly
[Table~\ref{tab:K_removed_chi}].
The largest spin susceptibility eigenvalues at M and K therefore exceed
that at $\Gamma$ in the $q_z=0$ plane.

\begin{table}[tbp]
\caption{Largest eigenvalue of the 6-MO RPA spin susceptibility
matrix $\chi^S(\mathbf q)$ in K$_2$Cr$_3$As$_3$ at
$U_{\mathrm{MO}}=0.35$~eV and $J_{\mathrm{MO}}/U_{\mathrm{MO}}=0.30$,
before and after removing the zone-corner regions of the $\gamma$ sheet
[Fig.~\ref{fig:fs_controls}(b)].
All three momenta lie in the $q_z=0$ plane.
The Fermi level is held fixed during the modification.}
\label{tab:K_removed_chi}
\begin{ruledtabular}
\begin{tabular}{lcc}
$\mathbf q$ & Unmodified model & Modified model\\[3pt]
\hline
$\Gamma$ & 19.56 & 2.90\\
M & 6.52 & 6.89\\
K & 7.11 & 7.71\\
\end{tabular}
\end{ruledtabular}
\end{table}

The pairing competition changes accordingly.
Although $p_z$ remains leading at weak interactions,
singlet eigenvalues grow more rapidly with increasing
$U_{\mathrm{MO}}$ and eventually overtake it
[Fig.~\ref{fig:fs_controls}(c)].
The phase diagram of the modified model contains a substantial
$(d_{xz},d_{yz})$ region and a smaller $s$-wave region near
the magnetic instability, in addition to the triplet
$p_z$ and $f$ regions [Fig.~\ref{fig:fs_controls}(d)].
At $U_{\mathrm{MO}}=0.35$~eV and
$J_{\mathrm{MO}}/U_{\mathrm{MO}}=0.30$,  the $d$-wave pairing eigenvalue 
is slightly larger than that of $p_z$.
Its pairing strength is dominated by intrasheet scattering
on the quasi-1D $\beta$ sheet; the largest intersheet
contribution, $\gamma$--$\beta$, is much smaller [Table~\ref{tab:fs_pairing}].
Thus, the dominant contribution shifts from $\gamma$--$\gamma$ scattering
for the $p_z$ state of the unmodified model to $\beta$--$\beta$ scattering
for the $d$-wave state of the modified model [Table~\ref{tab:fs_pairing}].

The states removed from the zone-corner regions of the $\gamma$ sheet have predominantly
upper-triangle $\mathrm{MO}_{xy,\pm}^{\mathrm{II}}$ character
[Fig.~\ref{fig:mo_bands_fs}(c)]. These MOs also dominate the FM 
mode at $\mathbf q=0$ [Table~\ref{tab:spin_modes} and Fig.~\ref{fig:mo_spin_chi}(j)].
Removing these states strongly suppresses the FM response
and allows singlet pairing to become competitive.
These results identify the zone-corner states with upper-triangle MO character
as important for FM-assisted triplet pairing in K$_2$Cr$_3$As$_3$.
After removal of these regions, the remaining FS qualitatively resembles
that of Cs$_2$Cr$_3$As$_3$
[Figs.~\ref{fig:mo_bands_fs}(d) and \ref{fig:fs_controls}(b)].
The modified model also shows a reduced FM response and enhanced
$d$- and $s$-wave singlet competition, consistent with the trends in
Cs$_2$Cr$_3$As$_3$ [Figs.~\ref{fig:mo_spin_chi}(f),(p) and
\ref{fig:pairing_competition}(b)].

\section{Discussion and Conclusion}
In summary, our symmetry-adapted 6-MO analysis shows 
how the upper-triangle $\mathrm{MO}_{xy,\pm}^{\mathrm{II}}$ 
orbital doublet can support different magnetic responses depending on 
its distribution across the FS. In K$_2$Cr$_3$As$_3$, 
this doublet dominates the zone-corner regions of the $\gamma$ sheet,
which support FM-assisted triplet pairing. The suppression of the FM response upon 
removing these regions supports this interpretation. In Cs$_2$Cr$_3$As$_3$, 
the corresponding weight lies mainly on quasi-1D sheets and is associated with 
enhanced finite-momentum fluctuations. Triplet pairing remains 
leading over a broad parameter region, while stronger interactions 
enhance singlet competition, with $d$-wave pairing becoming leading 
and $s$-wave pairing remaining subleading near the magnetic instability.

Relativistic band calculations show that SOC splits the $\gamma$ band of
K$_2$Cr$_3$As$_3$ by about $60$~meV near K, but the zone-corner regions of the
$\gamma$-band FS persist~\cite{Jiang2015,Xu2020}.
These states may therefore continue to support the FM fluctuations that favor
triplet pairing in our calculations.
A $p_z$ triplet component can survive SOC if its $\mathbf d(\mathbf k)$ vector
is collinear with the local spin--orbit field $\mathbf g(\mathbf k)$ over the
FS regions where the gap is appreciable~\cite{Xu2020,Frigeri2004}.
We thus expect the leading state to retain predominantly triplet character in
regions of the phase diagram where the triplet channel is clearly favored
without SOC.

The 6-MO framework complements earlier 3-orbital descriptions of 
FM-assisted triplet pairing by resolving the distinct triangle character of 
the relevant electronic states~\cite{Wu2015Triplet}. 
Within the connected $\gamma$ sheet of K$_2$Cr$_3$As$_3$, 
the zone-centre and zone-corner regions predominantly
carry lower-triangle $\mathrm{MO}_{xy,\pm}^{\mathrm I}$ 
and upper-triangle $\mathrm{MO}_{xy,\pm}^{\mathrm{II}}$ character, respectively. 
These orbital doublets share $E'$ symmetry but are centered on inequivalent Cr triangles. 
Retaining both doublets preserves their distinct local interaction channels 
in the projection onto FS states. The explicitly constructed MO Wannier functions 
also provide a microscopic benchmark for the interaction parametrization. 
The two-parameter parametrization reduces the number of independent 
interaction parameters while retaining all 6 MOs. 

The orbital-resolved picture provides a microscopic interpretation of 
the weaker FM response in Cs$_2$Cr$_3$As$_3$ found in earlier 
atomic-orbital RPA calculations~\cite{Xu2020}. 
It is qualitatively consistent with NMR/NQR measurements 
reporting weaker low-energy Cr spin fluctuations in Cs$_2$Cr$_3$As$_3$ 
than in K$_2$Cr$_3$As$_3$~\cite{Zhi2016CsNMR}. 
The quasi-1D FS sheets support finite-momentum AFM responses 
both near K and at the axial wave vector $\mathbf Q^*$ along $\Gamma$--A~\cite{Xu2020}. 
Their association with AFM fluctuations is also consistent with 
inelastic neutron-scattering results and the interpretation of 
these excitations in terms of quasi-1D FS nesting~\cite{Taddei2017Neutron,Taddei2023Gapless}.

Our results suggest that electron doping could tune the balance between FM
and finite-momentum magnetic fluctuations in K$_2$Cr$_3$As$_3$
by changing the FS. If doping depletes the zone-corner $\gamma$-band states
with predominantly upper-triangle $\mathrm{MO}_{xy,\pm}^{\mathrm{II}}$ character,
their contribution to FM fluctuations should weaken.
As quasi-1D FS sheets become more prominent, 
finite-momentum AFM fluctuations could gain relative importance.
Hydrogenation may provide a route to this regime. H incorporation
effectively electron-dopes K$_2$Cr$_3$As$_3$ and an AFM insulating
state is observed near full hydrogenation~\cite{Li2023HydrogenAFM}.
Even if H--Cr hybridization modifies the band structure, 
this observation is qualitatively consistent with the shift toward AFM correlations 
suggested by our FS analysis.

Beyond carrier tuning, the symmetry-adapted MO basis offers a framework for 
exploring intertriangle Coulomb interactions, which are omitted 
from the present model. In Cs$_2$Cr$_3$As$_3$,
the substantial intertriangle component of the leading bare susceptibility mode 
at $\Gamma$~[Table~\ref{tab:spin_modes}] motivates examining how these 
interactions modify the magnetic response and pairing competition. 
Tuning the relative strengths of intertriangle and intratriangle interactions 
through changes in screening or triangle separation 
may offer a route to favoring triplet over singlet pairing.

\vspace*{0.7\baselineskip}
\begin{acknowledgments}
The authors thank Jin-Ke Bao, Jiangfan Wang, Fanlong Ning and Jianhui Dai for helpful discussions.
All calculations were performed at the High Performance Computing Center 
and Advanced Computing Center of Hangzhou Normal University,
as well as the High Performance Computing Center at the Center for 
Correlated Matter of Zhejiang University.
This work was supported by the National Key R\&D Program of China (Nos. 2022YFA1402202 \& 2024YFA1408303), as well as the National Natural Science Foundation of China (Nos. 12304175, 12674174).
\end{acknowledgments}

\noindent\textit{Note added.}---During the submission process, we became aware
of a related preprint by Yue et al.~\cite{Yue2026K233}, who used dynamical
mean-field theory to investigate the normal-state electronic structure of
K$_2$Cr$_3$As$_3$.

\bibliographystyle{apsrev4-1}
\bibliography{mo_233}

@article{PhysRevB.96.035147,
	author = {Shinaoka, Hiroshi and Otsuki, Junya and Ohzeki, Masayuki and Yoshimi, Kazuyoshi},
	doi = {10.1103/PhysRevB.96.035147},
	issue = {3},
	journal = {Phys. Rev. B},
	month = {Jul},
	numpages = {8},
	pages = {035147},
	publisher = {American Physical Society},
	title = {Compressing Green's function using intermediate representation between imaginary-time and real-frequency domains},
	url = {https://link.aps.org/doi/10.1103/PhysRevB.96.035147},
	volume = {96},
	year = {2017}}

@article{Bao2015,
	author = {Bao, Jin-Ke and Liu, Ji-Yong and Ma, Cong-Wei and Meng, Zhi-Hao and Tang, Zhang-Tu and Sun, Yun-Lei and Zhai, Hui-Fei and Jiang, Hao and Bai, Hua and Feng, Chun-Mu and Xu, Zhu-An and Cao, Guang-Han},
	doi = {10.1103/PhysRevX.5.011013},
	issue = {1},
	journal = {Phys. Rev. X},
	month = {Feb},
	numpages = {6},
	pages = {011013},
	publisher = {American Physical Society},
	title = {Superconductivity in Quasi-One-Dimensional ${\mathrm{K}}_{2}{\mathrm{Cr}}_{3}{\mathrm{As}}_{3}$ with Significant Electron Correlations},
	url = {https://link.aps.org/doi/10.1103/PhysRevX.5.011013},
	volume = {5},
	year = {2015}}

@article{Tang2015Rb,
	author = {Zhang-Tu Tang and Jin-Ke Bao and Yi Liu and Yun-Lei Sun and Abduweli Ablimit and Hui-Fei Zhai and Hao Jiang and Chun-Mu Feng and Zhu-An Xu and Guang-Han Cao},
	doi = {10.1103/PhysRevB.91.020506},
	journal = {Phys. Rev. B},
	pages = {020506},
	title = {Unconventional superconductivity in quasi-one-dimensional {Rb$_2$Cr$_3$As$_3$}},
	volume = {91},
	year = {2015}}

@article{Wang2015,
	author = {X. F. Wang and C. Roncaioli and C. Eckberg and H. Kim and J. Yong and Y. Nakajima and S. R. Saha and P. Y. Zavalij and J. Paglione},
	doi = {10.1103/PhysRevB.92.020508},
	journal = {Phys. Rev. B},
	pages = {020508},
	title = {Tunable electronic anisotropy in single-crystal {A$_2$Cr$_3$As$_3$ (A = K, Rb)} quasi-one-dimensional superconductors},
	volume = {92},
	year = {2015}}

@article{Mu2018,
	author = {Qing-Ge Mu and Bin-Bin Ruan and Bo-Jin Pan and Tong Liu and Jia Yu and Kang Zhao and Gen-Fu Chen and Zhi-An Ren},
	doi = {10.1103/PhysRevMaterials.2.034803},
	journal = {Phys. Rev. Materials},
	pages = {034803},
	title = {Ion-exchange synthesis and superconductivity at 8.6 {K} of {Na$_2$Cr$_3$As$_3$} with quasi-one-dimensional crystal structure},
	volume = {2},
	year = {2018}}

@article{Tang2015Cs,
	author = {Zhang-Tu Tang and Jin-Ke Bao and Zhen Wang and Hua Bai and Hao Jiang and Yi Liu and Hui-Fei Zhai and Chun-Mu Feng and Zhu-An Xu and Guang-Han Cao},
	doi = {10.1007/s40843-015-0021-x},
	journal = {Sci. China Mater.},
	pages = {16--20},
	title = {Superconductivity in quasi-one-dimensional {Cs$_2$Cr$_3$As$_3$} with large interchain distance},
	volume = {58},
	year = {2015}}

@article{Liu2016Impurity,
	author = {Yi Liu and Jin-Ke Bao and Hao-Kun Zuo and Abduweli Ablimit and Zhang-Tu Tang and Chun-Mu Feng and Zeng-Wei Zhu and Guang-Han Cao},
	doi = {10.1007/s11433-016-5788-6},
	journal = {Sci. China Phys. Mech. Astron.},
	pages = {657402},
	title = {Effect of impurity scattering on superconductivity in {K$_2$Cr$_3$As$_3$}},
	volume = {59},
	year = {2016}}

@article{Balakirev2015Hc2,
	author = {F. F. Balakirev and T. Kong and M. Jaime and R. D. McDonald and C. H. Mielke and A. Gurevich and P. C. Canfield and S. L. Bud'ko},
	doi = {10.1103/PhysRevB.91.220505},
	journal = {Phys. Rev. B},
	pages = {220505},
	title = {Anisotropy reversal of the upper critical field at low temperatures and spin-locked superconductivity in {K$_2$Cr$_3$As$_3$}},
	volume = {91},
	year = {2015}}

@article{Zuo2017Hc2,
	author = {Huakun Zuo and Jin-Ke Bao and Yi Liu and Jinhua Wang and Zhao Jin and Zhengcai Xia and Liang Li and Zhuan Xu and Jian Kang and Zengwei Zhu and Guang-Han Cao},
	doi = {10.1103/PhysRevB.95.014502},
	journal = {Phys. Rev. B},
	pages = {014502},
	title = {Temperature and angular dependence of the upper critical field in {K$_2$Cr$_3$As$_3$}},
	volume = {95},
	year = {2017}}

@article{Pang2015Nodes,
	author = {G. M. Pang and M. Smidman and W. B. Jiang and J. K. Bao and Z. F. Weng and Y. F. Wang and L. Jiao and J. L. Zhang and G. H. Cao and H. Q. Yuan},
	doi = {10.1103/PhysRevB.91.220502},
	journal = {Phys. Rev. B},
	pages = {220502},
	title = {Evidence for nodal superconductivity in quasi-one-dimensional {K$_2$Cr$_3$As$_3$}},
	volume = {91},
	year = {2015}}

@article{Shao2018SpecificHeat,
	author = {Y. T. Shao and X. X. Wu and L. Wang and Y. G. Shi and J. P. Hu and J. L. Luo},
	doi = {10.1209/0295-5075/123/57001},
	journal = {EPL},
	pages = {57001},
	title = {Evidence of line nodes in superconducting gap function in {K$_2$Cr$_3$As$_3$} from specific-heat measurements},
	volume = {123},
	year = {2018}}

@article{Adroja2015KMuSR,
	author = {D. T. Adroja and A. Bhattacharyya and M. Telling and Yu Feng and M. Smidman and B. Pan and J. Zhao and A. D. Hillier and F. L. Pratt and A. M. Strydom},
	doi = {10.1103/PhysRevB.92.134505},
	journal = {Phys. Rev. B},
	pages = {134505},
	title = {Superconducting ground state of quasi-one-dimensional {K$_2$Cr$_3$As$_3$} investigated using {$\mu$SR} measurements},
	volume = {92},
	year = {2015}}

@article{Adroja2017CsMuSR,
	author = {Devashibhai Adroja and Amitava Bhattacharyya and Michael Smidman and Adrian Hillier and Yu Feng and Bingying Pan and Jun Zhao and Martin R. Lees and Andre Strydom and Pabitra K. Biswas},
	doi = {10.7566/JPSJ.86.044710},
	journal = {J. Phys. Soc. Jpn.},
	pages = {044710},
	title = {Nodal Superconducting Gap Structure in the Quasi-One-Dimensional {Cs$_2$Cr$_3$As$_3$} Investigated Using {$\mu$SR} Measurements},
	volume = {86},
	year = {2017}}

@article{Yang2015RbNMR,
	author = {J. Yang and Z. T. Tang and G. H. Cao and Zheng, Guo-qing},
	doi = {10.1103/PhysRevLett.115.147002},
	journal = {Phys. Rev. Lett.},
	pages = {147002},
	title = {Ferromagnetic Spin Fluctuation and Unconventional Superconductivity in {Rb$_2$Cr$_3$As$_3$} Revealed by {$^{75}$As} NMR and NQR},
	volume = {115},
	year = {2015}}

@article{Yang2021Triplet,
	author = {Jie Yang and Jun Luo and Changjiang Yi and Youguo Shi and Yi Zhou and Zheng, Guo-qing},
	doi = {10.1126/sciadv.abl4432},
	journal = {Sci. Adv.},
	number = {52},
	pages = {eabl4432},
	title = {Spin-triplet superconductivity in {K$_2$Cr$_3$As$_3$}},
	volume = {7},
	year = {2021}}

@article{Luo2019FMQCP,
	author = {J. Luo and J. Yang and R. Zhou and Q. G. Mu and T. Liu and Ren, Zhi-an and C. J. Yi and Y. G. Shi and Zheng, Guo-qing},
	doi = {10.1103/PhysRevLett.123.047001},
	journal = {Phys. Rev. Lett.},
	pages = {047001},
	title = {Tuning the Distance to a Possible Ferromagnetic Quantum Critical Point in {$A_2$Cr$_3$As$_3$}},
	volume = {123},
	year = {2019}}

@article{Zhi2015NMR,
	author = {H. Z. Zhi and T. Imai and F. L. Ning and Jin-Ke Bao and Guang-Han Cao},
	doi = {10.1103/PhysRevLett.114.147004},
	journal = {Phys. Rev. Lett.},
	pages = {147004},
	title = {NMR Investigation of the Quasi-One-Dimensional Superconductor {K$_2$Cr$_3$As$_3$}},
	volume = {114},
	year = {2015}}

@article{Taddei2017Neutron,
	author = {K. M. Taddei and Q. Zheng and A. S. Sefat and C. de la Cruz},
	doi = {10.1103/PhysRevB.96.180506},
	journal = {Phys. Rev. B},
	pages = {180506},
	title = {Coupling of structure to magnetic and superconducting orders in quasi-one-dimensional {K$_2$Cr$_3$As$_3$}},
	volume = {96},
	year = {2017}}

@article{Taddei2023Gapless,
	author = {Keith M. Taddei and Bing-Hua Lei and Michael A. Susner and Hui-Fei Zhai and Thomas J. Bullard and Liurukara D. Sanjeewa and Qiang Zheng and Athena S. Sefat and Songxue Chi and Clarina dela Cruz and David J. Singh and Bing Lv},
	doi = {10.1103/PhysRevB.107.L180504},
	journal = {Phys. Rev. B},
	pages = {L180504},
	title = {Gapless spin excitations in the superconducting state of a quasi-one-dimensional spin-triplet superconductor},
	volume = {107},
	year = {2023}}

@article{Ogawa2026MultiplePhases,
	author = {Seigo Ogawa and Tomoki Miyoshi and Saki Uchida and Kazuaki Matano and Shinji Kawasaki and Yoshihiko Inada and Zheng, Guo-qing},
	doi = {10.1103/kykd-2nj4},
	journal = {Phys. Rev. Lett.},
	pages = {086003},
	title = {Multiple Phases in {K$_2$Cr$_3$As$_3$}: A Playground for Manipulating Topological Superconductivity},
	volume = {137},
	year = {2026}}

@article{Bao2015K133,
	author = {Jin-Ke Bao and Lin Li and Zhang-Tu Tang and Yi Liu and Yu-Ke Li and Hua Bai and Chun-Mu Feng and Zhu-An Xu and Guang-Han Cao},
	doi = {10.1103/PhysRevB.91.180404},
	journal = {Phys. Rev. B},
	pages = {180404},
	title = {Cluster spin-glass ground state in quasi-one-dimensional {KCr$_3$As$_3$}},
	volume = {91},
	year = {2015}}

@article{Mu2017K133,
	author = {Qing-Ge Mu and Bin-Bin Ruan and Bo-Jin Pan and Tong Liu and Jia Yu and Kang Zhao and Gen-Fu Chen and Zhi-An Ren},
	doi = {10.1103/PhysRevB.96.140504},
	journal = {Phys. Rev. B},
	pages = {140504},
	title = {Superconductivity at 5 {K} in quasi-one-dimensional {Cr}-based {KCr$_3$As$_3$} single crystals},
	volume = {96},
	year = {2017}}

@article{Tang2015ACr,
	author = {Zhang-Tu Tang and Jin-Ke Bao and Yi Liu and Hua Bai and Hao Jiang and Hui-Fei Zhai and Chun-Mu Feng and Zhu-An Xu and Guang-Han Cao},
	doi = {10.1007/s40843-015-0063-0},
	journal = {Sci. China Mater.},
	pages = {543--549},
	title = {Synthesis, crystal structure and physical properties of quasi-one-dimensional {ACr$_3$As$_3$ (A = Rb, Cs)}},
	volume = {58},
	year = {2015}}

@article{Liu2018Rb133,
	author = {Tong Liu and Qing-Ge Mu and Bo-Jin Pan and Jia Yu and Bin-Bin Ruan and Kang Zhao and Gen-Fu Chen and Zhi-An Ren},
	doi = {10.1209/0295-5075/120/27006},
	journal = {EPL},
	pages = {27006},
	title = {Superconductivity at 7.3 {K} in the 133-type {Cr}-based {RbCr$_3$As$_3$} single crystals},
	volume = {120},
	year = {2018}}

@article{Zhong2015MOBands,
	author = {Hanting Zhong and Xiao-Yong Feng and Hua Chen and Jianhui Dai},
	doi = {10.1103/PhysRevLett.115.227001},
	journal = {Phys. Rev. Lett.},
	pages = {227001},
	title = {Formation of Molecular-Orbital Bands in a Twisted Hubbard Tube: Implications for Unconventional Superconductivity in {K$_2$Cr$_3$As$_3$}},
	volume = {115},
	year = {2015}}

@article{Jiang2015,
	author = {Hao Jiang and Guanghan Cao and Chao Cao},
	doi = {10.1038/srep16054},
	journal = {Sci. Rep.},
	pages = {16054},
	title = {Electronic structure of quasi-one-dimensional superconductor {K$_2$Cr$_3$As$_3$} from first-principles calculations},
	volume = {5},
	year = {2015}}

@article{Frigeri2004,
	author = {P. A. Frigeri and D. F. Agterberg and A. Koga and M. Sigrist},
	doi = {10.1103/PhysRevLett.92.097001},
	journal = {Phys. Rev. Lett.},
	pages = {097001},
	title = {Superconductivity without Inversion Symmetry: {MnSi} versus {CePt$_3$Si}},
	volume = {92},
	year = {2004}}

@article{Xu2020,
	author = {Chenchao Xu and Ninghua Wu and Guo-Xiang Zhi and Bing-Hua Lei and Xu Duan and Fanlong Ning and Chao Cao and Qijin Chen},
	doi = {10.1038/s41524-020-0294-9},
	journal = {npj Comput. Mater.},
	pages = {30},
	title = {Coexistence of nontrivial topological properties and strong ferromagnetic fluctuations in quasi-one-dimensional {A$_2$Cr$_3$As$_3$}},
	volume = {6},
	year = {2020}}

@article{Wu2015Triplet,
	author = {Xianxin Wu and Fan Yang and Congcong Le and Heng Fan and Jiangping Hu},
	doi = {10.1103/PhysRevB.92.104511},
	journal = {Phys. Rev. B},
	pages = {104511},
	title = {Triplet {$p_z$}-wave pairing in quasi-one-dimensional {$A_2$Cr$_3$As$_3$} superconductors},
	volume = {92},
	year = {2015}}

@article{Zhou2017ThreeMO,
	author = {Yi Zhou and Chao Cao and Fu-Chun Zhang},
	doi = {10.1016/j.scib.2017.01.011},
	journal = {Sci. Bull.},
	pages = {208--211},
	title = {Theory for superconductivity in alkali chromium arsenides {$A_2$Cr$_3$As$_3$} ({$A$ = K, Rb, Cs})},
	volume = {62},
	year = {2017}}

@article{Zhang2016SixBand,
	author = {Li-Da Zhang and Xianxin Wu and Heng Fan and Fan Yang and Jiangping Hu},
	doi = {10.1209/0295-5075/113/37003},
	journal = {EPL},
	pages = {37003},
	title = {Revisitation of superconductivity in {K$_2$Cr$_3$As$_3$} based on the six-band model},
	volume = {113},
	year = {2016}}

@article{Zhang2019Singlet,
	author = {Li-Da Zhang and Xiaoming Zhang and Juan-Juan Hao and Wen Huang and Fan Yang},
	doi = {10.1103/PhysRevB.99.094511},
	journal = {Phys. Rev. B},
	pages = {094511},
	title = {Singlet {$s^{\pm}$}-wave pairing in quasi-one-dimensional {$A$Cr$_3$As$_3$} ({$A$ = K, Rb, Cs}) superconductors},
	volume = {99},
	year = {2019}}

@article{Wu2025RPA,
	author = {Siqi Wu and Chenchao Xu and Xiaoqun Wang and Hai-Qing Lin and Chao Cao and Guang-Han Cao},
	doi = {10.1038/s41467-025-56582-7},
	journal = {Nat. Commun.},
	pages = {1375},
	title = {Flat-band enhanced antiferromagnetic fluctuations and superconductivity in pressurized {CsCr$_3$Sb$_5$}},
	volume = {16},
	year = {2025}}

@article{Kubo2007,
	author = {Katsunori Kubo},
	doi = {10.1103/PhysRevB.75.224509},
	journal = {Phys. Rev. B},
	pages = {224509},
	title = {Pairing symmetry in a two-orbital {Hubbard} model on a square lattice},
	volume = {75},
	year = {2007}}

@article{Hirschfeld_2011,
	author = {P. J. Hirschfeld and M. M. Korshunov and I. I. Mazin},
	doi = {10.1088/0034-4885/74/12/124508},
	journal = {Rep. Prog. Phys.},
	number = {12},
	pages = {124508},
	title = {Gap symmetry and structure of {Fe}-based superconductors},
	volume = {74},
	year = {2011}}

@article{Maier2009GapAnisotropy,
	author = {T. A. Maier and S. Graser and D. J. Scalapino and P. J. Hirschfeld},
	doi = {10.1103/PhysRevB.79.224510},
	journal = {Phys. Rev. B},
	pages = {224510},
	title = {Origin of gap anisotropy in spin fluctuation models of the iron pnictides},
	volume = {79},
	year = {2009}}

@article{Zhi2016CsNMR,
	author = {Haizhao Zhi and Drake Lee and Takashi Imai and Zhangtu Tang and Yi Liu and Guanghan Cao},
	doi = {10.1103/PhysRevB.93.174508},
	journal = {Phys. Rev. B},
	pages = {174508},
	title = {{$^{133}$Cs} and {$^{75}$As} {NMR} investigation of the normal metallic state of quasi-one-dimensional {Cs$_2$Cr$_3$As$_3$}},
	volume = {93},
	year = {2016}}

@article{Li2023HydrogenAFM,
	author = {Bai-Zhuo Li and Si-Qi Wu and Jin-Jin Xiang and Qin-Qing Zhu and Yi Liu and Chao Cao and Guang-Han Cao},
	doi = {10.1007/s11433-022-1998-0},
	journal = {Sci. China Phys. Mech. Astron.},
	pages = {237411},
	title = {Antiferromagnetic insulating state in quasi-one-dimensional {K$_2$Cr$_3$As$_3$H}},
	volume = {66},
	year = {2023}}

@article{Giannozzi2017QE,
	author = {Giannozzi, P. and Andreussi, O. and Brumme, T. and Bunau, O. and Buongiorno Nardelli, M. and Calandra, M. and Car, R. and Cavazzoni, C. and Ceresoli, D. and Cococcioni, M. and Colonna, N. and Carnimeo, I. and Dal Corso, A. and de Gironcoli, S. and Delugas, P. and DiStasio, R. A. and Ferretti, A. and Floris, A. and Fratesi, G. and Fugallo, G. and Gebauer, R. and Gerstmann, U. and Giustino, F. and Gorni, T. and Jia, J. and Kawamura, M. and Ko, H.-Y. and Kokalj, A. and K{\"u}{\c{c}}{\"u}kbenli, E. and Lazzeri, M. and Marsili, M. and Marzari, N. and Mauri, F. and Nguyen, N. L. and Nguyen, H.-V. and Otero-de-la-Roza, A. and Paulatto, L. and Ponc{\'e}, S. and Rocca, D. and Sabatini, R. and Santra, B. and Schlipf, M. and Seitsonen, A. P. and Smogunov, A. and Timrov, I. and Thonhauser, T. and Umari, P. and Vast, N. and Wu, X. and Baroni, S.},
	doi = {10.1088/1361-648X/aa8f79},
	journal = {Journal of Physics: Condensed Matter},
	number = {46},
	pages = {465901},
	title = {Advanced capabilities for materials modelling with {Quantum ESPRESSO}},
	volume = {29},
	year = {2017}}

@article{Hamann2013ONCV,
	author = {Hamann, D. R.},
	doi = {10.1103/PhysRevB.88.085117},
	journal = {Phys. Rev. B},
	number = {8},
	pages = {085117},
	title = {Optimized norm-conserving {Vanderbilt} pseudopotentials},
	volume = {88},
	year = {2013}}

@article{Schlipf2015SG15,
	author = {Schlipf, Martin and Gygi, Fran{\c{c}}ois},
	doi = {10.1016/j.cpc.2015.05.011},
	journal = {Comput. Phys. Commun.},
	pages = {36--44},
	title = {Optimization algorithm for the generation of {ONCV} pseudopotentials},
	volume = {196},
	year = {2015}}

@article{Perdew1996PBE,
	author = {Perdew, John P. and Burke, Kieron and Ernzerhof, Matthias},
	doi = {10.1103/PhysRevLett.77.3865},
	journal = {Phys. Rev. Lett.},
	number = {18},
	pages = {3865--3868},
	title = {Generalized Gradient Approximation Made Simple},
	volume = {77},
	year = {1996}}

@article{Mostofi2008Wannier90,
	author = {Mostofi, Arash A. and Yates, Jonathan R. and Lee, Young-Su and Souza, Ivo and Vanderbilt, David and Marzari, Nicola},
	doi = {10.1016/j.cpc.2007.11.016},
	journal = {Comput. Phys. Commun.},
	number = {9},
	pages = {685--699},
	title = {{wannier90}: A tool for obtaining maximally-localised {Wannier} functions},
	volume = {178},
	year = {2008}}

@article{Wang2006WannierInterpolation,
	author = {Wang, Xinjie and Yates, Jonathan R. and Souza, Ivo and Vanderbilt, David},
	doi = {10.1103/PhysRevB.74.195118},
	journal = {Phys. Rev. B},
	number = {19},
	pages = {195118},
	title = {{Ab initio} calculation of the anomalous Hall conductivity by {Wannier} interpolation},
	volume = {74},
	year = {2006}}

@misc{Yue2026K233,
  author = {Changming Yue and Francesco Petocchi and Shintaro Takayoshi and Thierry Giamarchi and Philipp Werner},
  title = {Correlated electronic structure of {K$_2$Cr$_3$As$_3$}},
  year = {2026},
  eprint = {2612.09191},
  archivePrefix = {arXiv},
  primaryClass = {cond-mat.str-el}
}

\end{document}